\documentclass[12pt]{article}

\usepackage{geometry} 
\usepackage{amsthm,amssymb}
\usepackage{amsmath,amsfonts,latexsym}
\usepackage{latexsym}
\usepackage{float}
\usepackage{xcolor}
\usepackage{url}
\usepackage{comment}

\newtheorem{defi}{Definition}

\newtheorem{tm}{Theorem}
\newtheorem{lema}{Lemma}

\theoremstyle{remark}
\newtheorem{remark}{Remark}
\newtheorem{ex}[remark]{Example}

\title{McEliece-type cryptosystem based on propelinear codes}
\author{Dean Crnkovi\'c \thanks{Faculty of Mathematics, University of Rijeka, Radmile Matej\v ci\'c 2, 51000 Rijeka, Croatia. \texttt{deanc@math.uniri.hr}} \and
Andrea \v Svob \thanks{Corresponding author. Faculty of Mathematics, University of Rijeka, Radmile Matej\v ci\'c 2, 51000 Rijeka, Croatia. \texttt{asvob@math.uniri.hr}}
}
\date{\today}

\begin{document}
\maketitle

\begin{abstract}
Propelinear codes were introduced in 1989 by J. Rif\`{a}, J. M. Basart and L. Huguet, as a generalization of linear codes. In this paper we propose a cryptosystem based on propelinear codes with elementary abelian group structure that generalizes the cryptosystem based on linear codes that was introduced by R. J. McEliece in 1978.
\end{abstract}




\section{Introduction}\label{intro}

In 1978, Robert McEliece introduced a public-key cryptosystem based on linear codes (see \cite{mce}). Recently, McEliece's cryptosystem has attracted a lot of attention from researchers,
since it is a candidate for post-quantum cryptography (see \cite{nist}).

Propelinear codes were introduced in 1989 by J. Rif\`{a}, J. M. Basart and L. Huguet, as a generalization of linear codes \cite{rbh}.
Some of the recent results on propelinear codes, especially Hadamard full propelinear codes, can be found in \cite{bbr, bbr-rk, rs}.

In this paper, we generalize the McEliece cryptosystem to propelinear codes.
The paper is organized as follows. In Section \ref{prel}, we give basic information of propelinear codes. In Section \ref{miltiply}, we introduce a multiplication of a matrix whose rows are codewords of a propelinear code by a matrix with integer entries. In Section \ref{abelian}, we study propelinear codes with elementary abelian group structure.  
In Section  \ref{perm-prope}, we introduce an action of a permutation on a propelinear code. In Section \ref{cryptosystem}, we introduce a cryptosystem based on propelinear codes. In Section \ref{attacs}, we discuss security aspects of the proposed cryptosystem, and in Section \ref{conclusion} we give a conclusion.

\section{Preliminaries} \label{prel}

In this paper, we consider binary codes, i.e. codes that are subsets of ${\mathbb F}_2^n$. We assume that the reader is familiar with basic definitions and concepts of coding theory.
For background reading on coding theory, we refer the reader to \cite{FEC}.

Let $S_n$ be the symmetric group of permutations of the set $\{ 1, \ldots,n \}$. For any $\pi \in S_n$ and $x \in {\mathbb F}_2^n$, $x=(x_1,x_2, \ldots,x_n)$, we define 
$\pi(x)=(x_{\pi^{-1}(1)},x_{\pi^{-1}(2)}, \ldots,x_{\pi^{-1}(n)})$.

For $\pi \in S_n$ and $x,y \in {\mathbb F}_2^n$, $x=(x_1,x_2, \ldots,x_n)$, $y=(y_1,y_2, \ldots,y_n)$, we have
$$\pi(x+y)=((x+y)_{\pi^{-1}(1)},(x+y)_{\pi^{-1}(2)}, \ldots,(x+y)_{\pi^{-1}(n)})$$
$$=(x_{\pi^{-1}(1)}+y_{\pi^{-1}(1)},x_{\pi^{-1}(2)}+y_{\pi^{-1}(2)}, \ldots,x_{\pi^{-1}(n)}+y_{\pi^{-1}(n)})$$
$$=(x_{\pi^{-1}(1)},x_{\pi^{-1}(2)}, \ldots,x_{\pi^{-1}(n)}) + (y_{\pi^{-1}(1)},y_{\pi^{-1}(2)}, \ldots,y_{\pi^{-1}(n)})$$
$$=\pi(x)+\pi(y).$$

\begin{defi} \cite{rbh}
We say that a binary code $C$ of length $n$ has a propelinear structure if for each codeword $x \in C$ there exists a permutation $\pi_x \in S_n$ satisfying the following conditions for all $y \in C$:
\begin{itemize}
  \item[(i)] $x+ \pi_x(y) \in C$,
  \item[(ii)] $\pi_x \pi_y=\pi_z$, where $z=x+ \pi_x(y)$.
\end{itemize}
\end{defi}

Suppose that the code $C$ has a propelinear structure. Denote by $\star$ the binary operation such that $x \star y=x+\pi_x(y)$, for all $x,y \in C$. 
The structure $(C,\star)$ is a group, which is not abelian in general.
However, some propelinear codes are known to have an abelian group structure. In particular, Hadamard full propelinear codes, introduced in \cite{rs}, often have an abelian group structure. For example, some of the Hadamard full propelinear codes studied in \cite{bbr} by Bailera, Borges and Rif\`{a} have abelian group structure.

The zero vector $e$ is always a codeword of a propelinear code and $\pi_e=id$ is the identity permutation. Hence, $e$ is the identity element in $(C,\star)$ and $x^{-1}=\pi^{-1}_x(x)$, for all $x \in C$. 
We call $C^*= \{x^*=(x,\pi_x) | \ x \in C  \}$ a \emph{propelinear code}.
It holds that $x^* \star y^*=(x, \pi_x) \star (y, \pi_y)=(x+\pi_x(y),\pi_x \pi_y)$.
Note that every linear code $C$ is a propelinear code, taking $\pi_a=id$ for all $a \in C$.

The set of permutations $\Pi= \{ \pi_x \in S_n | \ x \in C \}$ of all elements of a propelinear code $C^*$ is a group with respect to the composition. The group $\Pi$ is called the associated group of the code $C^*$.

Note that by the definition of a propelinear structure, the projection from a propelinear code $C^*$ onto $C$, given by $(x, \pi_x) \rightarrow x$, is a bijection.

Propelinear codes were generalized in \cite{bmrs} for $q$-ary codes, where $q$ is a prime power.

\section{Multiplication by an integer} \label{miltiply}

In this section we introduce a multiplication of a matrix whose rows are codewords of a propelinear code by a matrix with integer entries. We will use this multiplication in the McEliece-type cryptosystem that we propose in this paper.

Let $x^*=(x, \pi_x)$ be a codeword of a propelinear code $C^*$. We define the multiplication of $x^*$ by a non-negative integer as follows
$$0 * x^*=e^*= (e, id), \ {\rm and} \ i * x^*=x^* \star ((i-1)*x^*), \ {\rm for} \ i \ge 1.$$

So, for a positive integer $i$ and a codeword $x^*=(x, \pi_x) \in C^*$ it holds that (see \cite{bbr})
$$i * x^* =(x + \pi_x(x)+ \ldots + \pi_x^{i-1}(x), \pi_x^i) .$$

Further, an inverse of the codeword $x^*$ with respect to the binary operation $\star$ is
$$-x^*=(\pi_x^{-1}(x),\pi_x^{-1}).$$

\begin{remark}
Note that the inverse of a codeword $x^*$ with respect to the operation $\star$ is sometimes denoted by $(x^*)^{-1}$, i.e. multiplicative notation is used. In this paper we use additive notation, to be consistent with the multiplication of a codeword by an integer matrix, that we introduce below. 
\end{remark}

For a positive integer $i$, we define
$$(-i)*x^*=-(i*x^*).$$

Further, for integers $r$ and $s$ and a codeword $x^*$ it holds that
$$r*(s*x^*)=(rs)*x^*.$$

\begin{lema}
Let $C^*$ be a propelinear code. For $x^*, y^* \in C^*$, it holds that
$$-(x^* \star y^*)= (-y^*) \star (-x^*).$$
Hence, if $C^*$ is an abelian propelinear code, i.e. a propelinear code such that the group $(C, \star)$ is abelian, then
$$-(x^* \star y^*)= (-x^*) \star (-y^*).$$
\end{lema}
\begin{proof}
It holds that
$$-(x^* \star y^*)=-((x, \pi_x) \star (y, \pi_y))=-(x+ \pi_x(y), \pi_x \pi_y)$$
$$=( (\pi_x \pi_y)^{-1} (x+ \pi_x(y)), (\pi_x \pi_y)^{-1} )=( \pi_y^{-1} \pi_x^{-1}(x) + \pi_y^{-1}(y), \pi_y^{-1} \pi_x^{-1} ).$$
On the other hand,
$$(-y^*) \star (-x^*)= (\pi_y^{-1}(y),\pi_y^{-1}) \star (\pi_x^{-1}(x),\pi_x^{-1})=(\pi_y^{-1}(y) +  \pi_y^{-1} \pi_x^{-1}(x), \pi_y^{-1} \pi_x^{-1} ).$$
\end{proof}

\begin{tm} \label{tm-distr}
Let $C^*$ be an abelian propelinear code. Further, let $x^*$ and $y^*$ be codewords of $C^*$. For an integer $s$ it holds that
$$s*(x^* \star y^*)=(s*x^*) \star (s*y^*).$$
\end{tm}
\begin{proof}
Let $s$ be a non-negative integer. It is trivial to see that the statement of the theorem holds for $s \in \{0,1,2 \}$. Assume that the statement holds for $s=i-1$, where $i$ is a positive integer. 
We prove that the statement holds for $s=i$. It holds that 
$$i*(x^* \star y^*)=(x^* \star y^*) \star ((i-1)*(x^* \star y^*))$$
$$=x^* \star y^* \star ((i-1)*x^*) \star ((i-1)*y^*)=(i*x^*) \star (i*y^*).$$

For a positive integer $s$, the following holds
$$-s*(x^* \star y^*)= - (s*(x^* \star y^*))= - ((s*x^*) \star (s* y^*))=(-s*x^*) \star (-s* y^*).$$
\end{proof}

Let $C^*$ be a propelinear code and let $x_1^*, x_2^*, \ldots, x_k^*$ be codewords of $C^*$. We define a multiplication of the matrix $X^*$ having the codewords $x_1^*, x_2^*, \ldots, x_k^*$ as rows by an integer $s$ in the following way
$$
s*X^*=
s *
  \left[
\begin{tabular}{c}
$x_1^*$          \\
$x_2^*$          \\
\vdots           \\
$x_k^*$         
\end{tabular}                 
\right]
=
  \left[
\begin{tabular}{c}
$s*x_1^*$          \\
$s*x_2^*$          \\
\vdots           \\
$s*x_k^*$         
\end{tabular}                 
\right].
$$

Further, for an $r \times k$ matrix $S=[s_{ij}]$ having integer entries, the multiplication of $X^*$ by $S$ is defined as follows
\begin{displaymath}
S*X^*=
  \left[
\begin{tabular}{cccc}
$s_{11}$  & $s_{12}$  & $\ldots$   & $s_{1k}$  \\
$s_{21}$  & $s_{22}$  & $\ldots$   & $s_{2k}$  \\
$\vdots$  & $\vdots$  & $\vdots$   & $\vdots$  \\
$s_{r1}$  & $s_{r2}$  & $\ldots$   & $s_{rk}$  \\
\end{tabular}                 
\right]
*
  \left[
\begin{tabular}{c}
$x_1^*$          \\
$x_2^*$          \\
\vdots           \\
$x_k^*$         
\end{tabular}                 
\right]
=
  \left[
\begin{tabular}{c}
$(s_{11}*x_1^*)$  $\star$ $(s_{12}*x_2^*)$  $\star$ $\ldots$  $\star$ $(s_{1k}*x_k^*)$  \\
$(s_{21}*x_1^*)$  $\star$ $(s_{22}*x_2^*)$  $\star$ $\ldots$  $\star$ $(s_{2k}*x_k^*)$  \\
$\vdots$ \hspace*{1.6cm}  $\vdots$ \hspace*{1.6cm}  $\vdots$ \hspace*{1.6cm}  $\vdots$  \\
$(s_{r1}*x_1^*)$  $\star$ $(s_{r2}*x_2^*)$  $\star$ $\ldots$  $\star$ $(s_{rk}*x_k^*)$  \\
\end{tabular}                 
\right].
\end{displaymath}

It is straightforward to check that the following theorem holds.

\begin{tm} \label{tm-multi}
Let $C^*$ be an abelian propelinear code and let $X^*$ be a matrix having codewords $x_1^*, x_2^*, \ldots, x_k^*$ of $C^*$ as rows. 
Further, let $M$ and $S$ be matrices of dimension $\ell \times r$ and $r \times k$, respectively, having integer entries. Then
$$M*(S*X^*)=(MS)*X^*.$$
\end{tm}

\begin{remark} \label{rem-Fp}
In the cryptosystem given in Section \ref{cryptosystem}, we use a propelinear code $C^*$ such that the group $(C, \star)$ is abelian of exponent $p$. Further, we use multiplication of a matrix $X^*$
having the codewords of $C^*$ as rows with a matrix having entries from the field ${\mathbb F}_p$. Since $(C, \star)$ has exponent $p$, this multiplication is well defined.
\end{remark}

\section{Abelian propelinear codes as vector spaces over ${\mathbb F}_p$} \label{abelian}

The exponent of a group is the smallest positive integer $n$ such that $g^n=1$ for every element $g$ in the group, where 1 is the identity element.
If the exponent of a group $G$ is 2, then $G$ is abelian (see \cite[Exc. 1.1.3]{robinson}).

\begin{tm}
Let $C^*$ be a propelinear code, such that the group $(C, \star)$ has exponent $2$. Then for every $x^*=(x, \pi_x) \in C^*$ it holds that
$$ \pi_x(x)=x, \ \pi_x^2=id.$$
\end{tm}
\begin{proof}
If $x^*=(x, \pi_x)$ is a codeword that is not equal to $e^*$, then $x^* \star x^*=e^*=(x+ \pi_x(x), \pi_x^2)=(e, id)$. It follows that $\pi_x^2=id$ and $x+ \pi_x(x)$ is the zero vector $e$. Hence, $\pi_x(x)=x$.
\end{proof}

An abelian group of exponent $p$, where $p$ is a prime number, is an elementary abelian $p$-group, i.e. a direct product of cyclic groups of order $p$ (see \cite[Exc. 1.4.8]{robinson}).
Moreover, if $G$ is abelian group of order $p^n$ and its exponent is a prime $p$, then $G$ is a vector space of dimension $n$ over the field ${\mathbb F}_p$ (see \cite[2.1.8, pp. 42]{ks}).
Hence, if $C^*$ is a propelinear code and $(C, \star)$ is an elementary abelian $p$-group, then $C^*$ can be regarded as a vector space over ${\mathbb F}_p$, where the operations $\star$ and $*$ are the addition in the vector space and the multiplication with a scalar, respectively. 

As an illustration, we give an example of a propelinear code $C^*$, such that the group $(C, \star)$ is an elementary abelian 2-group.

\begin{ex} \label{ex-Syl}
A Hadamard matrix of order $n$ is a $n \times n$ $(-1, 1)$-matrix $H$ such that $HH^{\top} = n I_{n}$, where $I_{n}$ is the identity matrix of order $n$ (see \cite{hadamard}). It is well known that a Hadamard matrix of order $n$ can exist only if $n$ = 1, 2 or $n \equiv 0 \mod 4$. The Hadamard conjecture states that these necessary conditions are also sufficient. The matrix obtained from a Hadamard matrix by replacing all 1’s by 0’s and all $-1$’s by 1’s is called a binary  Hadamard matrix. The binary code consisting of the rows of a binary Hadamard matrix of order $n$ and their complements is called a (binary) Hadamard code, which has length $n$, $2n$ codewords, and for $n \ge 2$ the minimum distance is $\frac{n}{2}$. A binary code is called a Hadamard propelinear code if it is a Hadamard code and a propelinear code.
A Hadamard full propelinear code is a Hadamard propelinear code C such that for every $a \in C$, $a \neq e$, $a \neq u$, where $u$ is the all-one vector, the permutation $\pi_a$ has no fixed coordinate and $\pi_e = \pi_u = id$ (see \cite{rs}).

Examples of Hadamard matrices were first constructed by Sylvester in 1867 (see \cite{sylvester}). Sylvester defined matrices of order $2^k$, for a non-negative integer $k$, in the following way
$$ 
H_1=[1], \quad H_2=
  \left[
\begin{tabular}{r r}
1   &  1     \\
1   & -1    
\end{tabular}                 
\right],
$$
and in general, $H_{2^k}=H_2 \otimes H_{2^{k-1}}$, for a positive integer $k$. Matrices defined in this way are Hadamard matrices, called Sylvester Hadamard matrices.

Let $C_4$ be the Hadamard code obtained from the matrix $H_4$. The code $C^*_4$, consisting of codewords $(e,id)$, $((0,1,0,1),(1,3)(2,4))$, ((0,0,1,1),(1,2)(3,4)), ((0,1,1,0),(1,4)(2,3)), $(u,id)$, 
$((1,0,1,0),(1,3)(2,4))$, ((1,1,0,0),(1,2)(3,4)), ((1,0,0,1),(1,4)(2,3)), is a Hadamard full propelinear code, and the group $(C_4, \star)$ is an elementary abelian 2-group of order eight.

Let us observe the code $C_{2^k}$ obtained from the Sylvester Hadamard matrix $H_{2^k}$, where $k \ge 3$. If $r_1, r_2, \ldots , r_{2^k}$ are codewords of the code $C_{2^{k-1}}$, then each codeword of the code $C_{2^k}$ is of the form $(s_i,t_i)$, for some $i=1,2, \ldots , 2^k$, where $s_i$ and $t_i$ are equal to $r_i$ or $r_i+u$. To each codeword $(s_i,t_i)$ we assign the permutation that acts on both parts $s_i$ and $t_i$ in the same way as the permutation $\pi_{r_i}$ acts on $r_i$. The code $C^*_{2^k}$ defined in this way is a Hadamard propelinear code having elementary abelian 2-group 
$(C_{2^k}, \star)$. The codes $C^*_{2^k}$, $k \ge 2$, have the properties given in Table \ref{table}.
\begin{table}[H] 
\begin{center} 
\begin{tabular}{|c|c|}
\hline
property & value   \\
\hline
\hline
length of the code $C^*_{2^k}$ & $2^k$       \\ 
number of codewords            & $2^{k+1}$   \\ 
minimum distance               & $2^{k-1}$   \\
group $(C_{2^k},\star)$        & $C_2^{k+1}$ \\
associated group $\Pi_{2^k}$   & $C_2^2$     \\
\hline
\hline
\end{tabular}
\caption{Properties of the Hadamard propelinear codes $C^*_{2^k}$, $k \ge 2$} \label{table}
\end{center}
\end{table}

Note that $C^*_{2^k}$ is a full Hadamard propelinear code only for $k=2$. It is well-known that $C_{2^k}$ is a linear code with parameters $[2^k, k+1, 2^{k-1}]_2$, 
the so-called Reed-Muller code $RM(1,k)$. In this example we equip these codes with a nontrivial propelinear structure. 
\end{ex}

\section{Permuting propelinear codes} \label{perm-prope}

In this section we introduce an action of a permutation on a propelinear code $C^*$ that produces another propelinear code, isomorphic to $C^*$. 

Let $C$ be a binary code of length $n$, and let $C^*= \{x^*=(x,\pi_x) | \ x \in C  \}$ be a propelinear code. For $f \in S_n$ and $x^*=(x,\pi_x) \in C^*$, define 
$$f(x^*)=f((x,\pi_x))=(f(x),f \pi_x f^{-1}).$$

The code 
$$C'^*= \{ x'^*= f(x^*)= (f(x),f \pi_{x} f^{-1}) | \ x^*=(x, \pi_x) \in C^*  \}$$

is a propelinear code and the group $(C', \star)$ is isomorphic to the group $(C, \star)$. Further, if $C^*$ is a full propelinear code, then $C'^*$ is a full propelinear code too.

We regard $C^*$ as a subgroup of the semidirect product ${\mathbb F}_2^n \rtimes  S_n$, with multiplication $(x, \pi) \star (y, \sigma) = (x + \pi (y), \pi \sigma)$. 
For $f \in S_n$, the mapping $(x, \pi) \mapsto (f(x), f \pi f^{-1})$ is an automorphism of this semidirect product.
The action of a permutation $f \in S_n$ on the propelinear code $C^*$ can be extended to the action of $f$ on any $y^*=(y, \pi_y)$, where $y \in {\mathbb F}_2^n$ and $\pi_y \in S_n$, such that
$f(y^*)=f((y,\pi_y))=(f(y),f \pi_y f^{-1})$.

For codewords $x^*=(x, \pi_x)$ and $y^*=(y, \pi_y)$ from a propelinear code $C^*$, it holds that 
$$f(x^*) \star f(y^*)= (f(x),f \pi_x f^{-1}) \star (f(y),f \pi_y f^{-1}) = (f(x)+ f \pi_x f^{-1}(f(y)), f \pi_x f^{-1}f \pi_y f^{-1})$$
$$=(f(x)+ f \pi_x(y), f \pi_x\pi_y f^{-1})=(f(x+ \pi_x(y)), f \pi_x\pi_y f^{-1})=f(x+\pi_x(y),\pi_x\pi_y)=f(x^* \star y^*).$$

So, $2*(f(x^*))=f(x^*) \star f(x^*)=f(x^* \star x^*)=f(2 * x^*)$ and more generally,
$$s*(f(x^*))=f(s * x^*),$$
for every non-negative integer $s$.

Let $x_1^*, x_2^*, \ldots, x_k^*$ be codewords of a propelinear code $C^*$, where $x_i^*=(x_i,\pi_{x_i})$, for $i=1,2, \ldots,k$.
Further, let $X^*$ be the matrix having the codewords $x_1^*, x_2^*, \ldots, x_k^*$ as rows. Then a permutation $f$ acts on $X^*$ in the following way
$$
f(X^*)=
  \left[
\begin{tabular}{c}
$f(x_1^*)$     \\
$f(x_2^*)$     \\
\vdots       \\
$f(x_k^*)$       
\end{tabular}                 
\right] =
  \left[
\begin{tabular}{c|c}
$f(x_1)$  & $f \pi_{x_1} f^{-1}$   \\
$f(x_2)$  & $f \pi_{x_2} f^{-1}$   \\
\vdots    &    \vdots              \\
$f(x_k)$  & $f \pi_{x_k} f^{-1}$     
\end{tabular}                 
\right].
$$

For an $r \times k$ integer matrix $S=[s_{ij}]$, the following holds
$$f(S*X^*)=S*(f(X^*)).$$

\section{Cryptosystem based on propelinear codes} \label{cryptosystem}

In this section we give the algorithms for the cryptosystem based on propelinear codes, namely a probabilistic key generation algorithm, a probabilistic encryption algorithm and a deterministic decryption algorithm.

\subsection{Key generation algorithm}

A private and a public key are generated as follows.

\begin{itemize}
 \item The system designer (Alice) selects an abelian propelinear code $C^*$, such that the corresponding binary code $C$ of length $n$ is capable of correcting $t$ errors.  
 Suppose that the group $(C, \star)$ has exponent $p$, where $p$ is a prime. Then $C^*$ is a vector space over the field ${\mathbb F}_p$.
 \item Alice then chooses generators $g_1^*=(g_1,\pi_{g_1}), g_2^*=(g_2,\pi_{g_2}), \ldots, g_k^*=(g_k,\pi_{g_k})$ that form a basis of the vector space $C^*$. 
These generators determine the matrix $G^*=[G | G_p]$,
where $G$ has the codewords $g_1,g_2, \ldots, g_k$ of $C$ as its rows, and the rows of $G_p$ are the permutations $\pi_{g_1}, \pi_{g_2}, \ldots, \pi_{g_k}$.
 \item Alice selects a permutation $f \in S_n$ and a random $k \times k$ non-singular matrix $S$ with entries from ${\mathbb F}_p$, and calculates the matrix $G'=S*f(G^*)=S*f([G|G_p])$. 
 \item Alice's public key is $(G',t)$, and her private key is $(S,f,A)$, where $A$ is an efficient decoding algorithm for the code $C$ that also enables the efficient determination of the coordinates of the decoded codeword in the chosen basis of $C^*$.
\end{itemize}

\subsection{Encryption Algorithm E}

Bob divides the data that he wishes to send to Alice into blocks of length $k$. Suppose that $m=(m_1,m_2, \ldots, m_k)$ is such a block, where $m_i \in {\mathbb F}_p$, for $i=1,2, \ldots, k$. 
The message $m$, is encrypted in the following way.

\begin{itemize}
 \item Bob computes the vector $a^*=(a,\pi_a)= m * G'=m*(S*f(G^*))=(mS)*f(G^*)$.
 \item Bob generates a random binary vector $u$ of weight $t$.
 \item Bob computes the vector $b=a+u$ and sends it to Alice. Note that the addition $a+u$ is performed in ${\mathbb F}_2$.
\end{itemize}

\subsection{Decryption Algorithm D}

Upon receiving the ciphertext $b$, Alice decrypts the message in the following way.

\begin{itemize}
 \item Alice computes the vector $c=f^{-1}(b)$, where $f^{-1}$ is the inverse of $f$. 
 \item By decoding the vector $c$ using the decoding algorithm $A$, Alice obtains the vector $z\in C$, and hence the vector $z^*=(z,\pi_z)$. Knowing $z^*\in C^*$, 
       Alice determines the coordinate vector $m'\in\mathbb{F}_p^k$ such that $z^*=m'\ast G^*$.
 \item Alice computes the message $m=m'  S^{-1}$.
\end{itemize}

\begin{tm} \label{main-tm}
Let $C^*$ be a propelinear code, such that the corresponding binary code $C$ of length $n$ is capable of correcting $t$ errors. Further, let $(C, \star)$ be an abelian group of exponent $p$, where $p$ is a prime number. If the message $m \in {\mathbb F}_p^k$ is encrypted using Algorithm E and the vector $b$ is obtained, then the message $m$ is correctly decrypted using Algorithm D.
\end{tm}
\begin{proof}
By the encryption algorithm, 
$$a^* = m * G' = (mS) * f(G^*) = f((mS) * G^*).$$ 

Let $z^* = (z, \pi_z) = (mS) * G^*$. Then $a = f(z)$. Since $b = a + u$, we have
$$c = f^{-1}(b) = f^{-1}(a + u) = z + f^{-1}(u).$$

As $f$ is a coordinate permutation, the vector $(f^{-1}(u))$ has weight $t$. Therefore, the algorithm $A$ uniquely decodes $c$ to $z$. By the definition of a propelinear structure, 
$z$ uniquely determines $z^*$. Since $G^*$ is a basis, the coordinate vector $m' = mS$ can be determined. Hence, $m=m'S^{-1}$.
\end{proof}

\begin{remark}
If $C$ is a binary linear code equipped with the trivial propelinear structure, i.e. $\pi_x = id$ for every $x \in C$, the proposed cryptosystem coincides with the McEliece cryptosystem. Therefore, the cryptosystem introduced in this paper is a generalization of the McEliece cryptosystem to elementary abelian propelinear codes. 
\end{remark}

\section{Security aspects} \label{attacs}

Suppose that an eavesdropper intercepts the ciphertext $b$ and wants to recover the message $m$. First, he can try to recover $G^*$ from $G'$ and the vector $u$ knowing its weight $t$. Second, the eavesdropper can try to recover $m$ directly from $b$, without knowing the private key. 

To recover $G^*$ from $G'$, the eavesdropper has to determine the permutation $f$ and the regular matrix $S$. There are $n!$ possibilities for $f$ and 
$|GL(k,p)| = \Pi_{i=0}^{k-1} (p^k - p^i)$  possibilities for $S$. Moreover, there is $\binom{n}{t}$ possibilities for the vector $u$, where $n$ is the length of the binary code $C$.  

Recovering $m$ directly from $b$, without knowing the private key, is related to decoding arbitrary elementary abelian propelinear code of length $n$ in the presence of $t$ errors, that should be further investigated. Note that Berlekamp, McEliece and van Tilborg proved that the general decoding problem for linear codes is NP-complete (see \cite{np}), which suggests that the general decoding problem for elementary abelian propelinear codes is also NP-complete.

\begin{remark}
The Hadamard codes in Example \ref{ex-Syl} are intended only to illustrate the algebraic construction. The security of message recovery depends on the choice of the underlying family of propelinear codes and the computational difficulty of decoding the corresponding public codes. A detailed security analysis of specific families is left for future research.
\end{remark}

\section{Conclusion} \label{conclusion}

In this paper, we propose a cryptosystem based on propelinear codes with elementary abelian group structure. 
First, we define the multiplication of a matrix whose rows are codewords of a propelinear code by an integer matrix, as well as permuting such a matrix. Then we use this multiplication and permutations to introduce the cryptosystem.
Propelinear codes were introduced in 1989 by Rif\`{a}, Basart and Huguet (see \cite{rbh}) as a generalization of linear codes. Accordingly, propelinear codes have more complex structure than linear codes. The cryptosystem that we introduce can be seen as a generalization of the McEliece cryptosystem, that uses linear codes.

\section{Statements and Declarations}

\subsection{Funding}
This work was supported by the {\rm C}roatian Science Foundation under the project number HRZZ-IP-2022-10-4571 and by European Union-NextGenerationEU, project number uniri-iz-25-46-KonGeoGraGru.

\subsection{Availability of data and material}
Not applicable.

\subsection{Competing Interests} 
The authors declare no competing interests.

\end{document}